\documentclass[twocolumn, tighten, twocolappendix]{aastex7}

\usepackage{amsmath}
\usepackage{xcolor}

\defcitealias{zhu_romanxyz_2026}{Paper~I}
\newcommand{\drVersion}{v1.0p}
\newcommand{\pipeVersion}{1.0}

\newcommand{\romancalVersion}{1.2.0}

\newcommand{\zaccTol}{0.005}
\newcommand{\zaccN}{557}

\newcommand{\zaccFrac}{97\%}

\newcommand{\zaccSigmaKms}{269}
\newcommand{\fieldJName}{J269+65}
\newcommand{\nSample}{8,408}
\newcommand{\zLo}{0.5}
\newcommand{\zHi}{4.0}

\newcommand{\lineLimFiveSigMain}{4.0}

\newcommand{\nMgGalRobOne}{10}
\newcommand{\nMgGalRobOneExp}{4.0}
\newcommand{\nMgAbsRobOne}{9}

\newcommand{\mgPvalRobOne}{0.009}

\newcommand{\nMgAbsFootRob}{73}
\newcommand{\nMgAbsHaloRob}{3}
\newcommand{\mgHaloPkpc}{74}

\newcommand{\mgZloRob}{0.8}
\newcommand{\mgZhiRob}{1.9}

\newcommand{\nMgAbsUsed}{242}
\newcommand{\nMgSightUsed}{164}
\newcommand{\mgDvWindow}{1,000}
\newcommand{\nShuffle}{200}

\newcommand{\mgRzeroAg}{3.7}
\newcommand{\mgRzeroAgErr}{0.3}

\newcommand{\litDuttaRzero}{4.3}
\newcommand{\litDuttaRzeroHi}{2.9}
\newcommand{\litDuttaRzeroLo}{1.4}
\newcommand{\litDuttaGamma}{2.2}

\newcommand{\agnN}{8}

\newcommand{\agnNQso}{286}
\newcommand{\agnQsoZlo}{1.96}
\newcommand{\agnQsoZhi}{2.83}

\newcommand{\agnBq}{3.64}

\newcommand{\agnPrjGalDef}{5.3}
\newcommand{\agnPrjGalDefErr}{1.0}

\newcommand{\agnPrjQsoDef}{5.6}
\newcommand{\agnPrjQsoDefErr}{2.2}
\newcommand{\agnPrjQsoModDef}{9.9}
\newcommand{\agnPrjQsoProxDef}{5.4}
\newcommand{\agnPrjDiff}{0.3}
\newcommand{\agnPrjDiffErr}{2.6}
\newcommand{\agnPrjRperp}{8}
\newcommand{\agnPrjRpar}{7.6}
\newcommand{\agnPrjNPair}{124}
\newcommand{\agnPrjNPairOut}{94}
\newcommand{\agnPrjNQso}{102}
\newcommand{\agnNCandNoDesi}{4}
\newcommand{\agnNCandDesi}{4}

\newcommand{\agnNCandNoDesiSixteen}{2}

\newcommand{\agnNPairNoDesiSixteen}{5}

\newcommand{\xcBgImplied}{1.9}

\newcommand{\xcLitOursPct}{3.2\%}

\newcommand{\cpForestALow}{0.59}
\newcommand{\cpForestAHigh}{1.44}
\newcommand{\cpForestAErrLow}{0.24}
\newcommand{\cpForestAErrHigh}{0.24}
\newcommand{\cpForestDA}{0.85}
\newcommand{\cpForestDAErr}{0.38}

\newcommand{\cpDB}{0.49}
\newcommand{\cpDBErr}{0.53}

\newcommand{\cpPredDA}{0.21}
\newcommand{\cpPredDAErr}{0.24}

\newcommand{\cpDiffErr}{0.44}

\newcommand{\cpNMock}{100}
\newcommand{\cpMockSlope}{1.16}

\newcommand{\cpMockPredSd}{0.17}

\newcommand{\nSightBuffer}{959}

\newcommand{\nRobustForest}{1247}

\newcommand{\nRobustZtwoOII}{264}

\newcommand{\robustForestZmax}{2.74}

\newcommand{\areaSpec}{1.09}
\newcommand{\areaDeep}{0.42}

\newcommand{\covRperpNarrow}{7}
\newcommand{\covNGal}{1,224}

\newcommand{\covZPhot}{0.03}

\newcommand{\covNPairAll}{3,167}

\newcommand{\covDFNarrowPct}{0.8}
\newcommand{\covDFNarrowPctErr}{1.1}

\newcommand{\covNPairNarrow}{393}

\newcommand{\covScatTenFrac}{27}

\newcommand{\covModPhotFrac}{3}

\newcommand{\dmSlopeRob}{\ensuremath{+}0.022}
\newcommand{\dmSlopeErrRob}{0.007}

\newcommand{\dmSlopePredRob}{0.026}

\newcommand{\dmSlopeFluxRob}{\ensuremath{+}0.022}
\newcommand{\dmSlopeFluxErrRob}{0.007}

\newcommand{\dmNNonPosRob}{24}

\newcommand{\segL}{20}
\newcommand{\segR}{20}

\newcommand{\densMedCons}{897}

\newcommand{\densMedOpt}{704}

\newcommand{\tierDeepArea}{19.2}

\newcommand{\hlwasAreaLo}{332}
\newcommand{\hlwasAreaHi}{979}
\newcommand{\desiQsoDens}{50}

\newcommand{\fpMassErrMedLo}{0.015}
\newcommand{\fpMassErrMedHi}{0.028}

\newcommand{\fpMassResErrMedLo}{0.017}
\newcommand{\fpMassResErrMedHi}{0.035}

\newcommand{\fpMassClustMockBias}{0.04}
\newcommand{\fpMassClustMockIn}{0.26}

\newcommand{\fpInV}{400}

\newcommand{\fpInFracOuterPct}{60}

\newcommand{\fpInNPairCoreMed}{500--1,900}

\newcommand{\fpInNPairCoreObs}{3}

\newcommand{\fpInDefMeas}{10.4}
\newcommand{\fpInDefMeasErr}{4.7}

\newcommand{\fpForestHyp}{200}
\newcommand{\fpForestGainShell}{2.3}

\newcommand{\nForestQso}{238}

\newcommand{\nForestQsoAll}{281}
\newcommand{\nForestBalDrop}{14}

\newcommand{\nForestDla}{34}
\newcommand{\dlaNhiMin}{20.3}

\newcommand{\nSubDLA}{69}

\newcommand{\gpNMass}{1219}
\newcommand{\gpMassMed}{9.9}
\newcommand{\gpMassLo}{9.4}
\newcommand{\gpMassHi}{10.6}
\newcommand{\gpNExtrap}{570}

\newcommand{\gpEnvR}{20}

\newcommand{\gpTierNCen}{231}

\newcommand{\gpTierNSwitch}{74}

\newcommand{\meLogMLo}{9.5}
\newcommand{\meLogMHi}{10.3}

\newcommand{\meNEW}{1196}
\newcommand{\meEWMed}{262}

\newcommand{\meDAEW}{\ensuremath{-}0.82}

\newcommand{\meEWMassCorr}{\ensuremath{-}0.68}

\newcommand{\meDAMassAtL}{0.68}

\newcommand{\meNMassAtL}{1196}
\newcommand{\meDALAtMass}{0.19}

\newcommand{\meEnvAOne}{\ensuremath{-}0.03}

\newcommand{\meEnvAFour}{1.95}

\newcommand{\meDADenseOuter}{\ensuremath{-}0.05}

\newcommand{\meDLDenseOuter}{0.74}

\newcommand{\meDAEWErrAdopt}{0.32}

\newcommand{\meDAMassAtLErrAdopt}{0.36}
\newcommand{\meDALAtMassErrAdopt}{0.38}

\newcommand{\meDADenseOuterErrAdopt}{0.51}

\newcommand{\meSplitErrScale}{1.09}

\newcommand{\mfNQso}{99}

\newcommand{\mfSNMin}{3}
\newcommand{\mfLamLo}{1070}
\newcommand{\mfLamHi}{1160}
\newcommand{\mfLamBrk}{1200}

\newcommand{\mfZlo}{2.0}
\newcommand{\mfZhi}{3.6}

\newcommand{\mfRatio}{0.994}
\newcommand{\mfRatioErr}{0.011}
\newcommand{\mfMaxDev}{5}
\newcommand{\mfWinLo}{1280}
\newcommand{\mfWinHi}{1470}

\newcommand{\mfUsedLo}{-2}
\newcommand{\mfUsedHi}{10}

\newcommand{\mgWbNabs}{9}

\newcommand{\mgWbNinMag}{5}

\newcommand{\mgWbDesiZlo}{0.3}
\newcommand{\mgWbDesiZhi}{2.5}
\newcommand{\mgWbDesiWhalf}{0.3}

\newcommand{\sigmaChi}{3.8}
\newcommand{\bF}{\ensuremath{-}0.108}
\newcommand{\betaF}{1.74}
\newcommand{\bg}{1.90}

\newcommand{\purityForest}{97\%}
\newcommand{\purityOiiiN}{71}
\newcommand{\purityOiiiOk}{65}
\newcommand{\purityOiiiPct}{92\%}
\newcommand{\purityOiiiAUp}{6}
\newcommand{\purityOiiiZN}{14}
\newcommand{\purityOiiiZOk}{12}

\newcommand{\purityOiiiZAUp}{13}

\newcommand{\coslaCmpc}{22}

\newcommand{\rvCutAShiftMax}{0.02}

\newcommand{\rvFbarAShiftMax}{0.002}

\newcommand{\rvSegTenWSlope}{\ensuremath{+}0.020}
\newcommand{\rvSegTenWErr}{0.005}

\newcommand{\rvSegTenWPred}{0.019}

\newcommand{\rvSegTwentyWSlope}{\ensuremath{+}0.022}
\newcommand{\rvSegTwentyWErr}{0.007}

\newcommand{\rvSegTwentyWPred}{0.026}

\newcommand{\rvSegFiftyWSlope}{\ensuremath{+}0.010}
\newcommand{\rvSegFiftyWErr}{0.009}

\newcommand{\rvSegFiftyWPred}{0.027}

\newcommand{\rvOverTwoBelowMed}{38}

\newcommand{\rvHalfOverTwoOfStrongLin}{17}

\newcommand{\rvHalfOverTwoOfStrongNull}{10}

\newcommand{\txCovDef}{1.7}
\newcommand{\txCovDefErr}{0.4}
\newcommand{\txStrongOverFrac}{19}
\newcommand{\txOverBase}{11}
\newcommand{\gpBVVega}{0.11}

\newcommand{\txMLNorm}{\ensuremath{-0.093}}
\newcommand{\txBVClipLo}{\ensuremath{-0.1}}
\newcommand{\txBVClipHi}{1.0}
\newcommand{\txAlphaUV}{\ensuremath{-0.44}}
\newcommand{\txAlphaEUV}{\ensuremath{-1.76}}
\newcommand{\txGammaUVB}{1.04}
\newcommand{\txMedAreaNow}{2,283}
\newcommand{\txZRef}{2.33}
\newcommand{\txBFExp}{2.9}
\newcommand{\txRSmooth}{0.5}

\newcommand{\valNullN}{2,000}

\newcommand{\valNullMean}{0.13}
\newcommand{\valNullSd}{0.17}

\newcommand{\valLooN}{93}
\newcommand{\valLooMin}{0.96}
\newcommand{\valLooMax}{1.04}

\newcommand{\valStructN}{168}
\newcommand{\valStructDA}{\ensuremath{-}0.04}
\newcommand{\valStructDAErr}{0.04}

\newcommand{\valZdegErrNat}{0.17}

\newcommand{\valZdegErrOneCent}{1.2}

\newcommand{\valZdegErrTwoCent}{3.8}

\newcommand{\valPzErr}{70}

\newcommand{\xcARob}{1.00}
\newcommand{\xcAErrRob}{0.17}

\newcommand{\xcBootScaleRob}{1.18}

\newcommand{\xcABigRob}{0.98}
\newcommand{\xcAErrBigRob}{0.16}

\newcommand{\xcAAllRob}{0.99}

\newcommand{\xcNullExpRob}{0.16}
\newcommand{\xcNPairInnerRob}{106}
\newcommand{\xcNSightInnerRob}{33}

\newcommand{\xcASubDLARob}{1.00}

\newcommand{\romanxyz}{RomanXYZ}
\newcommand{\Ha}{H$\alpha$}
\newcommand{\Hb}{H$\beta$}
\newcommand{\Lya}{Ly$\alpha$}
\newcommand{\OIII}{[O\,\textsc{iii}]}
\newcommand{\OII}{[O\,\textsc{ii}]}
\newcommand{\MgII}{Mg\,\textsc{ii}}

\newcommand{\HI}{H\,\textsc{i}}
\newcommand{\kms}{km~s$^{-1}$}

\shorttitle{\romanxyz\ III. The IGM--Galaxy Connection at Cosmic Noon}
\shortauthors{Zhu et al.}

\begin{document}

\title{\romanxyz\ III. A First Look at the Intergalactic Medium--Galaxy Connection at Cosmic Noon with Roman Grism Spectroscopy}

\author[0000-0003-3307-7525]{Yongda Zhu}
\affiliation{Steward Observatory, University of Arizona, 933 North Cherry Avenue, Tucson, AZ 85721, USA}
\email[show]{yongdaz@arizona.edu}

\author[0000-0003-4651-8510]{Jiani Ding}
\affiliation{Steward Observatory, University of Arizona, 933 North Cherry Avenue, Tucson, AZ 85721, USA}
\email{jianiding@arizona.edu}

\author[0000-0002-5367-8021]{Minghao Yue}
\affiliation{Steward Observatory, University of Arizona, 933 North Cherry Avenue, Tucson, AZ 85721, USA}
\email{yuemh@arizona.edu}

\author[0000-0003-3310-0131]{Xiaohui Fan}
\affiliation{Steward Observatory, University of Arizona, 933 North Cherry Avenue, Tucson, AZ 85721, USA}
\email{xfan@arizona.edu}

\author[0000-0003-1344-9475]{Eiichi Egami}
\affiliation{Steward Observatory, University of Arizona, 933 North Cherry Avenue, Tucson, AZ 85721, USA}
\email{egami@arizona.edu}

\author[0000-0003-2344-263X]{George D. Becker}
\affiliation{Department of Physics and Astronomy, University of California, Riverside, CA 92521, USA}
\email{george.becker@ucr.edu}

\author[0000-0001-5211-1958]{Laura C. Keating}
\affiliation{Institute for Astronomy, University of Edinburgh, Royal Observatory, Edinburgh, EH9 3HJ, UK}
\email{laura.keating@ed.ac.uk}

\author[0000-0002-8651-9879]{Andrew J. Bunker}
\affiliation{Department of Physics, University of Oxford, Denys Wilkinson Building, Keble Road, Oxford, OX1 3RH, UK}
\email{andy.bunker@physics.ox.ac.uk}

\author[0000-0002-1894-3301]{Tim Eifler}
\affiliation{Steward Observatory, University of Arizona, 933 North Cherry Avenue, Tucson, AZ 85721, USA}
\email{timeifler@arizona.edu}

\author[0009-0008-1839-2969]{Fabian Hervas-Peters}
\affiliation{Steward Observatory, University of Arizona, 933 North Cherry Avenue, Tucson, AZ 85721, USA}
\email{fhervaspeters@arizona.edu}

\author[0009-0003-7532-3197]{Arshia Akhtarkavan}
\affiliation{Steward Observatory, University of Arizona, 933 North Cherry Avenue, Tucson, AZ 85721, USA}
\email{aakhtarkavan@arizona.edu}

\author[0000-0002-6184-9097]{Jaclyn B. Champagne}
\affiliation{Space Telescope Science Institute, 3700 San Martin Drive, Baltimore, MD 21218, USA}
\email{jchampagne@stsci.edu}

\author[0000-0002-4982-0208]{Yu-Hsiu Huang}
\affiliation{Steward Observatory, University of Arizona, 933 North Cherry Avenue, Tucson, AZ 85721, USA}
\email{yhhuang@arizona.edu}

\author[0000-0001-7673-2257]{Zhiyuan Ji}
\affiliation{Steward Observatory, University of Arizona, 933 North Cherry Avenue, Tucson, AZ 85721, USA}
\email{zhiyuanji@arizona.edu}

\author[0000-0002-5768-738X]{Xiangyu Jin}
\affiliation{Department of Astronomy, University of Michigan, 1085 South University Avenue, Ann Arbor, MI 48109, USA}
\email{jxiangyu@umich.edu}

\author[0000-0001-8356-2014]{Elisabeth Krause}
\affiliation{Steward Observatory, University of Arizona, 933 North Cherry Avenue, Tucson, AZ 85721, USA}
\affiliation{Department of Physics, University of Arizona, 1118 East Fourth Street, Tucson, AZ 85721, USA}
\email{krausee@arizona.edu}

\author[0000-0002-2725-302X]{Yongming Liang}
\affiliation{National Astronomical Observatory of Japan, 2-21-1 Osawa, Mitaka, Tokyo 181-8588, Japan}
\affiliation{Institute for Cosmic Ray Research, The University of Tokyo, 5-1-5 Kashiwanoha, Kashiwa, Chiba 277-8582, Japan}
\email{yongming.liang@nao.ac.jp}

\author[0000-0001-6052-4234]{Xiaojing Lin}
\affiliation{Department of Astronomy, School of Science, Westlake University, Hangzhou, Zhejiang 310030, P. R. China}
\email{xiaojinglin.astro@gmail.com}

\author[0000-0003-4247-0169]{Yichen Liu}
\affiliation{Steward Observatory, University of Arizona, 933 North Cherry Avenue, Tucson, AZ 85721, USA}
\email{yichenliu@arizona.edu}

\author[0000-0002-6221-1829]{Jianwei Lyu}
\affiliation{School of Astronomy and Space Science, Nanjing University, Nanjing 210093, P. R. China}
\affiliation{Key Laboratory of Modern Astronomy and Astrophysics, Nanjing University, Ministry of Education, Nanjing 210093, P. R. China}
\email{jianwei@nju.edu.cn}

\author[0009-0003-5402-4809]{Zheng Ma}
\affiliation{Steward Observatory, University of Arizona, 933 North Cherry Avenue, Tucson, AZ 85721, USA}
\email{mazh@arizona.edu}

\author[0009-0002-7190-9775]{Emily Macbeth}
\affiliation{Steward Observatory, University of Arizona, 933 North Cherry Avenue, Tucson, AZ 85721, USA}
\email{macbeth@arizona.edu}

\author[0000-0002-9226-5350]{Sangeeta Malhotra}
\affiliation{Astrophysics Science Division, Goddard Space Flight Center, Greenbelt, MD 20771, USA}
\email{sangeeta.malhotra@nasa.gov}

\author[0009-0006-2158-9784]{Katherine Panebianco}
\affiliation{Steward Observatory, University of Arizona, 933 North Cherry Avenue, Tucson, AZ 85721, USA}
\email{kpanebianco@arizona.edu}

\author[0000-0003-4924-5941]{Maria Pudoka}
\affiliation{Steward Observatory, University of Arizona, 933 North Cherry Avenue, Tucson, AZ 85721, USA}
\email{pudoka@arizona.edu}

\author[0000-0001-8630-2031]{D\'avid Pusk\'as}
\affiliation{Steward Observatory, University of Arizona, 933 North Cherry Avenue, Tucson, AZ 85721, USA}
\email{dpuskas@arizona.edu}

\author[0000-0002-1501-454X]{James E. Rhoads}
\affiliation{Astrophysics Science Division, Goddard Space Flight Center, Greenbelt, MD 20771, USA}
\email{james.e.rhoads@nasa.gov}

\author[0000-0002-5104-8245]{Pierluigi Rinaldi}
\affiliation{Department of Astronomy, The University of Texas at Austin, Austin, TX 78712, USA}
\affiliation{Cosmic Frontier Center, The University of Texas at Austin, Austin, TX 78712, USA}
\email{prinaldi@utexas.edu}

\author[0000-0002-4622-6617]{Fengwu Sun}
\affiliation{Department of Astronomy, School of Science, Westlake University, Hangzhou, Zhejiang 310030, P. R. China}
\email{sunfengwu@westlake.edu.cn}

\author[0000-0001-6561-9443]{Yang Sun}
\affiliation{Steward Observatory, University of Arizona, 933 North Cherry Avenue, Tucson, AZ 85721, USA}
\email{sunyang@arizona.edu}

\author[0000-0003-0747-1780]{Wei Leong Tee}
\affiliation{Department of Astronomy and Astrophysics, The Pennsylvania State University, 525 Davey Lab, University Park, PA 16802, USA}
\email{wmt5159@psu.edu}

\author[0000-0002-7633-431X]{Feige Wang}
\affiliation{Department of Astronomy, University of Michigan, 1085 South University Avenue, Ann Arbor, MI 48109, USA}
\email{fgwang@umich.edu}

\author[0000-0001-9262-9997]{Christopher N. A. Willmer}
\affiliation{Steward Observatory, University of Arizona, 933 North Cherry Avenue, Tucson, AZ 85721, USA}
\email{cnaw@as.arizona.edu}

\author[0000-0003-0871-8941]{Jiachuan Xu}
\affiliation{Department of Physics, Northeastern University, Boston, MA, 02115, USA}
\email{jiac.xu@northeastern.edu}

\author[0000-0001-5287-4242]{Jinyi Yang}
\affiliation{Department of Astronomy, University of Michigan, 1085 South University Avenue, Ann Arbor, MI 48109, USA}
\email{jyyangas@umich.edu}

\author[0000-0002-1574-2045]{Junyu Zhang}
\affiliation{Steward Observatory, University of Arizona, 933 North Cherry Avenue, Tucson, AZ 85721, USA}
\email{junyuzhang@arizona.edu}

\begin{abstract}
We investigate how \Lya\ absorption around galaxies at cosmic noon varies with their properties and environments. We use grism spectroscopy from the Nancy Grace Roman Space Telescope to map \nRobustForest\ \OIII+\Hb\ emitters at $z\simeq2.0$--2.7 across the \areaSpec~deg$^{2}$ \fieldJName\ commissioning field. Background quasar spectra from the Dark Energy Spectroscopic Instrument (DESI) trace the intervening neutral hydrogen. At 4--16 comoving Mpc (cMpc) from these galaxies, the mean \Lya\ transmission is \xcLitOursPct\ below the cosmic mean. The absorption rises with the number of neighboring galaxies, as expected if galaxies and gas trace the same underlying matter distribution. We find indications of stronger absorption around galaxies with higher estimated stellar masses. Galaxy clustering predicts a smaller difference than we observe, although the uncertainties allow clustering to account for it. Quasars cluster more strongly than these galaxies, and the mean \Lya\ absorption around them is slightly higher, yet still consistent with that around the galaxies. Quasar radiation or redshift errors could reduce the measured absorption around quasars relative to the clustering prediction. We also find that Roman galaxies at lower redshift ($z=\mgZloRob$--\mgZhiRob) cluster around \MgII\ absorbers, which trace metal-enriched gas in the DESI quasar spectra. Our first look shows that Roman can probe how \Lya\ absorption varies with galaxy mass, nebular emission, and environment. Future Roman surveys will allow us to study how different galaxy populations shape the surrounding gas, from the scales of individual halos to tens of comoving Mpc.

\end{abstract}


\section{Introduction} \label{sec:intro}

The \Lya\ opacity of the intergalactic medium (IGM) depends on gas density, temperature, and the ionizing ultraviolet background (UVB). In denser gas, electrons and protons recombine more often, increasing the abundance of neutral hydrogen. At a given density, heating can slow recombination, and ionizing radiation can remove neutral atoms. These effects can act together around galaxies. More massive galaxies occupy denser environments, where the higher gas density should produce stronger absorption even without changes caused by the galaxies themselves. Radiation and outflows from the galaxies can also heat, ionize, or redistribute this gas.

At cosmic noon ($z\approx2$--3), when the cosmic star formation rate peaks \citep{madau_cosmic_2014}, galaxies occupy regions of enhanced \HI\ absorption. Spectroscopic surveys of Lyman-break galaxies (LBGs) found two decades ago that the \Lya\ forest of background quasars is more opaque within a few comoving Mpc (cMpc) of the galaxies \citep{adelberger_galaxies_2003,adelberger_connection_2005,crighton_vlt_2011}.
The Keck Baryonic Structure Survey (KBSS) finds the strongest \HI\ absorption within 300 proper kpc of galaxies and enhanced absorption out to several proper Mpc (1 proper Mpc is 3.3~cMpc at $z\approx2.3$; \citealp{rudie_gaseous_2012,rakic_neutral_2012,chen_keck_2020-1}), and MUSE finds stronger \HI\ absorption around groups of \Lya\ emitters (LAEs) at $z\approx3$--4 \citep{lofthouse_muse_2023,banerjee_musequbes_2025}.
Hydrodynamic simulations attribute this absorption mainly to the denser gas around galaxies \citep{turner_comparison_2017,sorini_fundamental_2018,nagamine_probing_2021,dong_effect_2024}.
On larger scales, \Lya-forest tomography uses densely sampled background galaxies and quasars to map the IGM in three dimensions over $\lesssim2$~deg$^{2}$ \citep{lee_observational_2014,lee_ly_2014,lee_first_2018,newman_latis_2020-1,horowitz_second_2022}. These maps reveal protoclusters and voids at $z\approx2$--2.5 \citep{stark_protocluster_2015,lee_shadow_2016,krolewski_detection_2018,newman_latis_2025} and, combined with galaxy redshifts, trace how the absorption depends on galaxy type and environment \citep{momose_environmental_2021,zhang_cross-correlations_2026}. Galaxies with photometric redshifts show weak correlations with the forest absorption \citep{mukae_cosmic_2017,scarlata_systematic_2025-1}. Strong \Lya\ absorption that stays coherent over $\sim$\coslaCmpc~cMpc in SDSS quasar spectra traces massive galaxy overdensities \citep{cai_mapping_2016,cai_mapping_2017,zheng_mammoth_2021,liang_statistical_2021}. DESI has also measured three-dimensional correlations of the forest extracted from background LBG spectra \citep{herrera-alcantar_lyman-_2025}. A remaining question is whether different kinds of galaxies produce different absorption, and how galaxies shape the surrounding gas.

Near the end of reionization ($z\approx6$), the balance between density and radiation is different. Large fluctuations in \Lya-forest opacity, damping wings, and higher-order Lyman-series absorption point to a patchy IGM in which reionization ends near $z\approx5.3$ \citep{becker_evidence_2015,bosman_new_2018,becker_evidence_2018,keating_long_2020,zhu_chasing_2021,zhu_long_2022,bosman_hydrogen_2022,zhu_damping_2024,becker_damping_2024,hashemi_constraining_2026,zhu_excess_2026}. Earlier surveys found an excess of \Lya\ transmission spikes 10--60~cMpc from LAEs and LBGs \citep{kakiichi_role_2018,meyer_role_2020}. The JWST surveys EIGER and ASPIRE identify \OIII\ emitters in narrow fields around quasars. Around these galaxies, the mean transmission is reduced within a few cMpc and enhanced farther out, where ionizing radiation from clustered neighbors raises the \HI\ photoionization rate \citep{kashino_eiger_2023,kakiichi_jwst_2025,kashino_eiger_2026,jin_probing_2026}. Radiation-hydrodynamic simulations reproduce this change with distance \citep{garaldi_thesan_2022,garaldi_galaxy-igm_2025} and follow how the IGM around galaxies evolves during and after reionization \citep{cain_introducing_2026}. Selecting galaxies through the same emission line at cosmic noon provides an important baseline for comparison with reionization-era samples.

\begin{figure*}[!t]
    \centering
    \includegraphics[width=\textwidth]{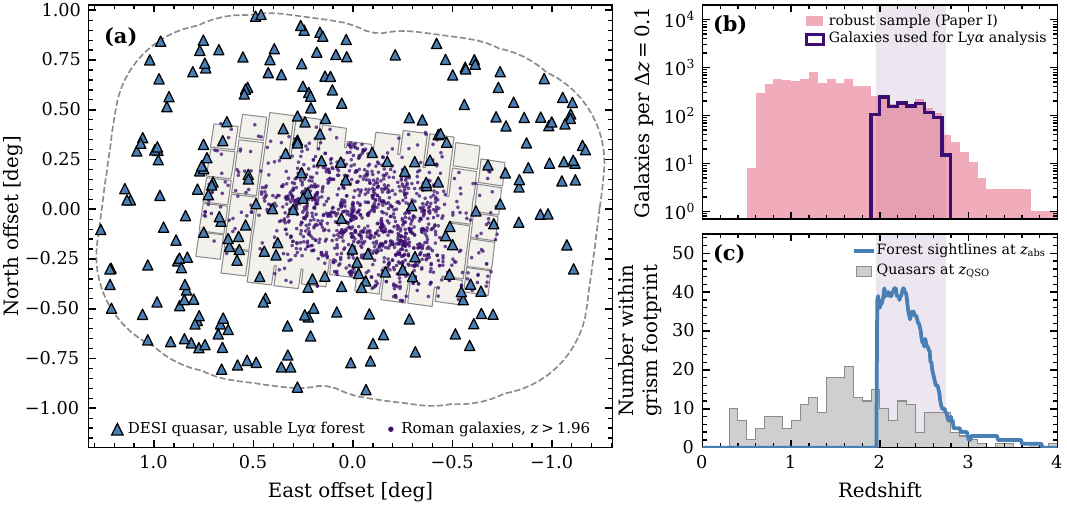}
    \caption{
    The \fieldJName\ field. \textbf{(a)}: Grism footprint (shaded), the \nRobustForest\ \OIII+\Hb\ emitters at $z>1.96$ (purple), and the \nForestQso\ DESI quasars with a usable \Lya\ forest (blue triangles). The dashed line marks the outer limit of the sightline sample, $0.5^{\circ}$ beyond the grism footprint. \textbf{(b)}: Redshift distributions of the robust Roman sample and of the emitters that pair with the forest. \textbf{(c)}: Emission redshifts of the DESI quasars in the footprint (gray) and the number of sightlines whose forest covers each absorption redshift (blue). Shading in (b) and (c) marks where the emitters and the forest overlap.
    }
    \label{fig:data}
\end{figure*}

In addition to emitting ionizing radiation, galaxies also exchange gas and metals with their surroundings through the circumgalactic medium (CGM; \citealp{tumlinson_circumgalactic_2017}), and \MgII\ absorbers trace cool, enriched gas around galaxies at intermediate redshifts \citep{bergeron_sample_1991,steidel_field_1994,churchill_low-_2000,kacprzak_halo_2011,nielsen_magiicat_2013,schroetter_muse_2021,lan_multiphase_2026}. Simulations resolve this cool gas in galaxy halos \citep{nelson_resolving_2020}.

Measuring these connections statistically requires galaxy redshifts and background sightlines over wide areas. The Nancy Grace Roman Space Telescope grism covers \Ha\ at $0.5<z<1.9$ and \OIII\ at $0.9<z<2.8$ across contiguous fields. The current design of its High Latitude Wide Area Survey (HLWAS) includes grism spectroscopy over \txMedAreaNow~deg$^{2}$ in a Medium tier and \tierDeepArea~deg$^{2}$ in a Deep tier \citep{wang_high_2022,observations_time_allocation_committee_roman_2025,the_hlis_project_infrastructure_team_high-latitude_2026}, much of it overlapping DESI quasar sightlines \citep{desi_collaboration_desi_2016,long_probing_2023}. Combining Roman galaxy catalogs with DESI sightlines allows us to compare galaxy properties, environments, and clustering with IGM absorption in the same volume. Multiband photometry and emission-line diagnostics also allow us to study the galaxy--IGM connection for different galaxy subpopulations.

Here we measure the galaxy--IGM connection along DESI quasar sightlines in the \fieldJName\ Roman commissioning field, which lies in the Euclid Deep Field North and overlaps a DESI survey-validation field \citep{desi_collaboration_validation_2024}. \citet{zhu_romanxyz_2026}, hereafter \citetalias{zhu_romanxyz_2026}, present the grism reduction with \romanxyz\ and the galaxy catalog. Section~\ref{sec:data} describes the data and methods, Section~\ref{sec:results} examines how \Lya\ absorption depends on galaxy properties and environment and compares the absorption around galaxies and quasars, Section~\ref{sec:forecast} describes what the HLWAS can test, and Section~\ref{sec:summary} gives our conclusions. Appendix~\ref{app:meanflux} checks the mean transmission. We use the flat $\Lambda$CDM cosmology of \citet{planck_collaboration_planck_2020} ($H_0=67.4$~\kms~Mpc$^{-1}$, $\Omega_{\rm m}=0.315$). Distances are comoving unless stated otherwise, and we convert published distances in $h^{-1}$~cMpc with $h=0.674$. We use AB magnitudes unless otherwise stated.

\section{Data and Methods} \label{sec:data}

\subsection{Roman galaxies and DESI sightlines} \label{sec:galaxies}

Our galaxies come from the commissioning observations of \fieldJName\ with the Roman Wide Field Instrument G150 grism \citepalias{zhu_romanxyz_2026}, with extracted spectra over \areaSpec~deg$^{2}$ (Figure~\ref{fig:data}). The central \areaDeep~deg$^{2}$ has a median $5\sigma$ line-flux limit of $\lineLimFiveSigMain\times10^{-17}$~erg~s$^{-1}$~cm$^{-2}$, comparable to or deeper than the HLWAS Deep-tier design. We use the \emph{robust} sample of \citetalias{zhu_romanxyz_2026} (\nSample\ galaxies at $\zLo<z<\zHi$), data release \drVersion\ (\romanxyz\ \pipeVersion, \url{https://romanxyz.org}; {\tt romancal} \romancalVersion, \citealp{brett_graham_spacetelescoperomancal_2026}), with line fluxes on the in-flight G150 flux scale. For the \Lya\ forest, we select the \nRobustForest\ robust galaxies at $z>1.96$ whose redshifts are anchored by \OIII+\Hb\ and exclude the \nRobustZtwoOII\ anchored by \OII. The selected sample extends to $z\simeq\robustForestZmax$. \citetalias{zhu_romanxyz_2026} compares the robust redshifts with NEXUS NIRSpec \citep{zhuang_nexus_2026-2} and DESI spectra. Among the \zaccN\ matched robust emitters with \Ha\ or \OIII\ in the grism band, \zaccFrac\ of the redshifts agree within $|\Delta z|<\zaccTol(1+z)$. We use this agreement fraction for the purity factor $p$ in the forest model. \Ha\ emitters dominate this comparison. For robust \OIII+\Hb\ emitters, \purityOiiiOk\ of \purityOiiiN\ redshifts agree (\purityOiiiPct), including \purityOiiiZOk\ of \purityOiiiZN\ at $z>1.96$. The amplitudes fitted in Section~\ref{sec:model} scale inversely with the purity, so these fractions would raise them by \purityOiiiAUp--\purityOiiiZAUp\%. Across all concordant reference redshifts, including those with neither line in the grism band, the velocity scatter is $\sigma_v=\zaccSigmaKms$~\kms.

To test whether the absorption depends on galaxy mass (Section~\ref{sec:massenv}), we estimate a stellar-mass proxy from rest-frame optical colors and luminosities. We first remove the contributions of \OIII, \Hb, and \OII\ from the Roman F087--F184, Euclid $YJH$, and HSC $zy$ photometry \citepalias{zhu_romanxyz_2026}. Where a companion line is not measured, we assume \OIII\,$\lambda5008$/\Hb$\;=5$, and we omit \OII\ when its flux is unavailable or nonpositive. We then estimate the continuum in rest-frame $B$ and $V$, interpolating where possible and extrapolating to at least one of the two bands for \gpNExtrap\ galaxies. We convert $B-V$ to the Vega system ($+\gpBVVega$~mag; \citealp{blanton_k-corrections_2007}) and restrict it to \txBVClipLo--\txBVClipHi, the range covered by the mass-to-light relation of \citet[Table~1]{bell_stellar_2001}. We apply this relation to the $V$-band luminosity, with a shift of \txMLNorm~dex to a Chabrier initial mass function \citep{bell_optical_2003}. This gives stellar-mass estimates for \gpNMass\ of the \nRobustForest\ emitters. The estimated masses have a median $\log_{10}(M_*/M_\odot)=\gpMassMed$, with 16th--84th percentiles of \gpMassLo--\gpMassHi. Uncertainties in the photometry and line subtraction limit their accuracy, so we use them only to rank galaxies within each redshift tercile and depth region. We use the rest-frame \OIII\ equivalent width (EW) to characterize the strength of nebular emission relative to the stellar continuum. For the \meNEW\ emitters anchored by \OIII, we divide the \OIII\,$\lambda5008$ luminosity by the line-subtracted continuum luminosity density at rest-frame 5500~\AA\ (median EW of \meEWMed~\AA) and rank the EWs in the same way.

To compare galaxies in different environments, we measure the local galaxy density by counting the other galaxies in the forest sample within a redshift-space sphere of radius \gpEnvR~cMpc. We denote this count by $N$. To estimate the expected count, $E$, we integrate the smoothed mean galaxy density over the observed part of the sphere, accounting for the variation in survey depth. We rank galaxies by $\log_{10}[(N+0.5)/(E+0.5)]$ and express their relative density as $N/E$.

For the background sightlines, we use the public DESI Data Release 1 coadded spectra \citep{desi_collaboration_data_2026} of the \nForestQsoAll\ quasars at $z\geq2.1$ within $0.5^{\circ}$ of the footprint. This $0.5^{\circ}$ buffer adds sightlines close to galaxies near the footprint edges. We use the \Lya\ forest at rest-frame wavelengths of 1040--1185~\AA, retaining only pixels at observed wavelengths above 3600~\AA. We exclude \nForestBalDrop\ quasars with broad absorption troughs. The DESI Early Data Release (EDR) catalog \citep{desi_collaboration_early_2024} lists \nForestDla\ damped \Lya\ absorbers (DLAs; $\log(N_{\rm HI}/{\rm cm^{-2}})>\dlaNhiMin$) along the remaining sightlines. We mask each DLA where its damping wings reduce the transmission below 0.8 and divide out the wings elsewhere. We discard pixels with noise $\sigma_\delta>5$ and keep forests with at least 50 pixels, leaving \nForestQso\ sightlines. The \agnNQso\ DESI quasars at $z=\agnQsoZlo$--\agnQsoZhi\ within the same area also serve as foreground objects (Section~\ref{sec:qso}).

To study metal-enriched gas at lower redshift (Section~\ref{sec:mgii}), we cross-reference all \nSightBuffer\ DR1 quasars within the footprint and its buffer, without the forest cuts, with the DESI EDR \MgII\ catalog \citep{napolitano_detecting_2023} by target ID. We require the DR1 and EDR quasar redshifts to agree within 0.05 and keep absorbers more than 5000~\kms\ below the quasar redshift. This leaves \nMgAbsUsed\ intervening systems at $z=\mgWbDesiZlo$--\mgWbDesiZhi\ along \nMgSightUsed\ sightlines. The catalog is about 50\% complete at $W_{2796}\approx\mgWbDesiWhalf$~\AA\ when averaged over redshift and spectral quality.

\subsection{\Lya\ transmission and the galaxy--forest correlation} \label{sec:model}

For each forest pixel, the continuum-normalized transmitted flux is $F=f/C$, where $f$ is the observed flux and $C$ is the quasar continuum. We measure its fractional departure from the mean transmission at the same redshift as $\delta_F=F/\bar F(z)-1$. We fit the continua following the DESI \Lya\ analyses \citep{adame_desi_2025} and adjust $\bar F$ in 20~\AA\ bins of observed wavelength so that the mean $\delta_F$ across sightlines is zero at each wavelength. We weight each pixel by $1/(\sigma_\delta^2+\sigma_{\rm LSS}^2)$, where $\sigma_\delta$ is the measurement noise in $\delta_F$ and $\sigma_{\rm LSS}^2$ is its intrinsic variance at that redshift, measured from the forests themselves. To account for the slowly varying modes removed by continuum fitting, we subtract the weighted mean and slope in $\ln\lambda$ from $\delta_F$ along each forest and apply the same projection to the model. Because the fit constrains only the product $C\bar F$, the choice of mean transmission matters little: starting from other estimates changes the amplitude $A$ defined below by at most \rvFbarAShiftMax. Appendix~\ref{app:meanflux} measures the absolute transmission independently. We plot $-100\langle\delta_F\rangle$, the percentage by which the mean transmission around galaxies falls below the mean at the same redshift. Larger positive values indicate stronger \Lya\ absorption.

\begin{figure*}[!t]
    \centering
    \includegraphics[width=\textwidth]{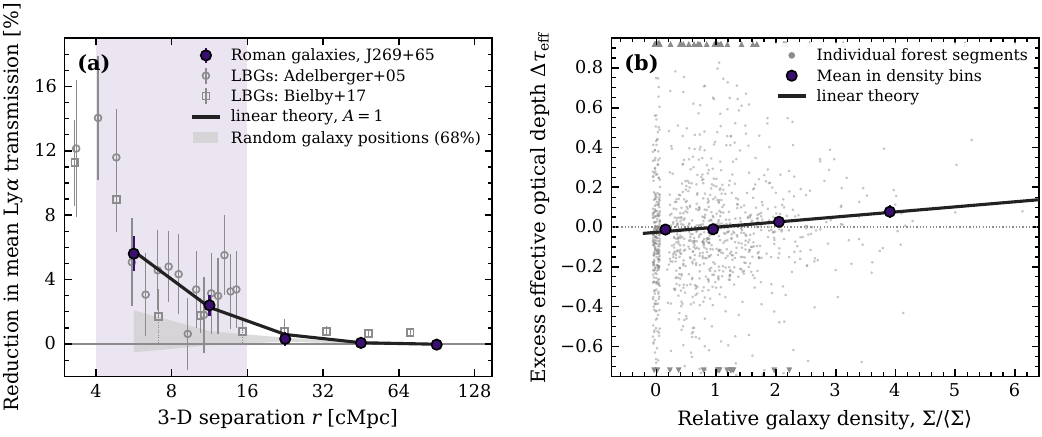}
    \caption{
    \Lya\ absorption around Roman galaxies. In panel (a), we plot $-100\langle\delta_F\rangle$, so positive values indicate transmission below the cosmic mean. \textbf{(a)}: Reduction in mean \Lya\ transmission relative to the cosmic mean in spherical shells around the \nRobustForest\ emitters, with quasar bootstrap errors scaled by \xcBootScaleRob. The line shows linear theory ($A=1$), purple shading the fitted 4--16~cMpc range, and the gray band the 68\% range for galaxies at random positions. Gray open symbols show LBG measurements at $z\approx2$--3 \citep[circles]{adelberger_connection_2005} and $z\approx2.8$ \citep[squares]{bielby_vlt_2017} in our sign convention and cosmology. Dotted lower bars extend below the axis of the original figure. \textbf{(b)}: Excess effective optical depth of \segL~cMpc forest segments versus the number of galaxies within \segR~cMpc relative to the expected number. Gray points show individual segments (triangles mark values outside the plotted $\Delta\tau_{\rm eff}$ range), purple points the weighted means with errors from resampling sightlines, and the line the linear prediction.
    }
    \label{fig:profile}
\end{figure*}

The galaxy--forest cross-correlation $\xi(r)$ is the weighted mean of $\delta_F$ over galaxy--pixel pairs at three-dimensional (3D) separation $r=(r_\perp^2+r_\parallel^2)^{1/2}$, following studies at $z\approx2$--3 \citep[e.g.,][]{adelberger_connection_2005,bielby_vlt_2017} and $z\approx6$ \citep[e.g.,][]{kakiichi_jwst_2025,jin_probing_2026}. On large scales, galaxies and the forest trace the matter overdensity with linear biases $b_g$ for galaxies and $b_F<0$ for the forest, and their cross-power spectrum is
\begin{equation}
\begin{split}
P_{gF}(k,\mu)={}&p\,b_g b_F\,(1+\beta_g\mu^2)(1+\beta_F\mu^2)\\
&\times P_{\rm L}(k)\,e^{-k^2\mu^2\sigma_\chi^2/2},
\end{split}
\end{equation}
where $\mu$ is the cosine of the angle to the line of sight, $P_{\rm L}$ is the linear matter power spectrum \citep{eisenstein_baryonic_1998}, the factors $1+\beta\mu^2$ describe redshift-space distortions \citep{kaiser_clustering_1987}, $\sigma_\chi=\sigmaChi$~cMpc is the line-of-sight smearing by grism redshift errors, and $p=\purityForest$ is the purity. We use the DESI forest parameters $b_F=\bF$ at $z=\txZRef$ and $\beta_F=\betaF$ \citep{adame_desi_2025}, scaling $|b_F|$ as $(1+z)^{\txBFExp}$, and the DESI LBG bias $b_g=\bg$ \citep{herrera-alcantar_lyman-_2025}. We set $\beta_g=f(z)/b_g$, where $f$ is the linear growth rate. When computing the radial profiles, we smooth the linear power spectrum by multiplying it by $\exp[-(kR_s)^2]$, with $R_s=\txRSmooth$~cMpc. We evaluate the projected model for the observed galaxy--pixel pairs and fit its amplitude over 4--16~cMpc, with $\xi_{\rm data}=A\,\xi_{\rm model}$. Thus, $A=1$ gives the absorption predicted by the linear model, and $A=0$ gives no excess absorption. Most of the measured signal lies in this range. Within 4~cMpc, only \xcNPairInnerRob\ galaxy--sightline pairs on \xcNSightInnerRob\ sightlines contribute, and the model depends on the redshift smearing. Beyond 16~cMpc, the expected signal in each shell is smaller than its uncertainty. The covariance comes from bootstrap resampling of quasars. In \cpNMock\ mock catalogs built with the survey geometry, observed sightlines, pixel weights, continuum projection, redshift errors, and purity, the scatter of $A$ is \xcBootScaleRob\ times the mean bootstrap error, so we multiply the bootstrap errors by this factor.

To compare galaxy subsamples, such as the higher- and lower-mass halves, we fit $A$ using each subsample's own galaxy--pixel pairs and model. We then predict its absorption from its clustering: we infer the galaxy bias from its cross-correlation with all emitters at projected separations of 2--16~cMpc and $|\Delta v|<1500$~\kms, and use this bias in the same projected model. We estimate the uncertainty in the difference between two sample halves by repeatedly dividing the sample at random. The resulting scatter is \meSplitErrScale\ times the bootstrap error. In mocks with two galaxy populations of known bias, the clustering prediction recovers their input difference with a slope of \cpMockSlope\ and a scatter of \cpMockPredSd. The model assumes the same relation between matter density and \Lya\ transmission around every galaxy.

\begin{figure*}[!t]
    \centering
    \includegraphics[width=\textwidth]{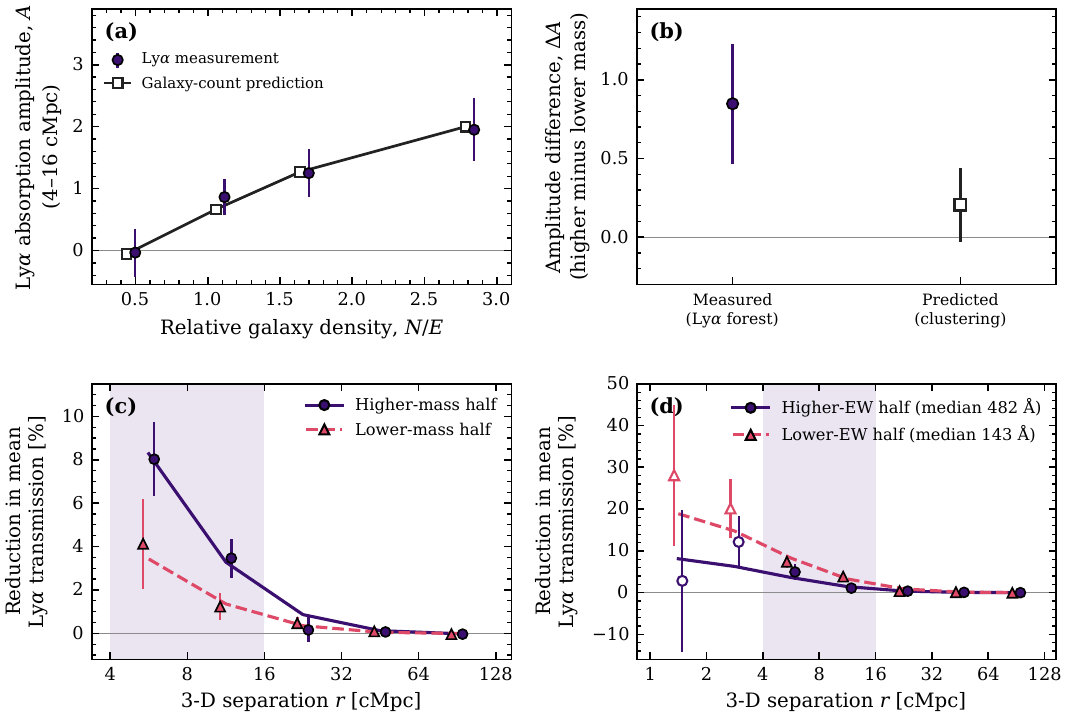}
    \caption{
    \Lya\ absorption around Roman galaxies as a function of environment, stellar mass, and nebular emission-line strength. The absorption increases with galaxy density and tends to be stronger around more massive galaxies and those with smaller \OIII\ EWs. The amplitude $A$ scales the linear-model absorption profile: $A=1$ gives the model prediction and $A=0$ gives no excess absorption. \textbf{(a)}: Amplitude $A$ in quartiles of relative galaxy density $N/E$ (Section~\ref{sec:galaxies}), placed at the quartile mean. Open squares show the amplitude predicted from the observed galaxy positions. \textbf{(b)}: The absorption amplitude of the higher-mass half minus that of the lower-mass half, measured from the forest and predicted from galaxy clustering. The measured difference is consistent with the clustering prediction within the uncertainties. \textbf{(c)}: Absorption around the higher-mass (circles; median $\log_{10}(M_*/M_\odot)=\meLogMHi$) and lower-mass (triangles; \meLogMLo) halves, with the linear model scaled by the fitted amplitude of each half. \textbf{(d)}: Same as panel (c), but for galaxies with higher and lower rest-frame \OIII\ equivalent widths (EWs). Open symbols mark the 1--4~cMpc shells, which are not used in the fit.
    }
    \label{fig:massenv}
\end{figure*}

We also test how forest opacity varies with the surrounding galaxy density. We divide each forest into \segL~cMpc segments, requiring the available forest pixels to span at least half the segment and at least half of a disk of radius \segR~cMpc around the sightline to lie within the footprint. For each segment, we count galaxies within \segR~cMpc of the sightline over the segment's redshift range and divide by the expected count, giving $\Sigma/\langle\Sigma\rangle$. We measure the excess effective optical depth as $\Delta\tau_{\rm eff}=-\ln(\langle F\rangle_w/\langle\bar F\rangle_w)$, with both weighted means evaluated over the same pixels. We weight each segment by $1/(\sigma_{\rm noise}^2+\sigma_{\rm P1D}^2)$, where $\sigma_{\rm noise}^2$ is the noise variance of its mean transmission and $\sigma_{\rm P1D}^2$ is the intrinsic forest variance on the segment length \citep{chabanier_one-dimensional_2019}. A nonpositive mean transmission leaves the logarithm undefined, so we exclude the \dmNNonPosRob\ segments with $\langle F\rangle_w\leq0$ from the opacity fit.

\section{How Galaxies Impact Intergalactic Gas} \label{sec:results}

\subsection{Dependence on galaxy properties and environment} \label{sec:massenv}

As Figure~\ref{fig:profile}a shows, the mean \Lya\ transmission at 4--16~cMpc from the \nRobustForest\ Roman \OIII+\Hb\ emitters is \xcLitOursPct\ below the cosmic mean, consistent with these galaxies being located in overdense regions of the IGM. We obtain this value by combining the 4--8 and 8--16~cMpc shells with inverse-variance weights. The linear model fits the profile with $A=\xcARob\pm\xcAErrRob$, corresponding to a galaxy bias of $b_g\approx\xcBgImplied$. This absorption lies between the LBG measurements of \citet{adelberger_connection_2005} and \citet{bielby_vlt_2017}.

The fitted amplitude changes little when we vary the fitting range or pixel selection, mask additional absorbers, or remove individual sightlines or galaxy concentrations. Including the shells within 4~cMpc gives $A=\xcAAllRob$, and extending the fit to 128~cMpc gives $A=\xcABigRob\pm\xcAErrBigRob$. Also masking the \nSubDLA\ additional absorbers in the EDR catalog with $\log(N_{\rm HI}/{\rm cm^{-2}})\leq\dlaNhiMin$ gives $A=\xcASubDLARob$. Removing the pixel-noise cut or smoothing the variance estimates changes $A$ by at most \rvCutAShiftMax, and removing each of the \valLooN\ contributing sightlines in turn gives $A=\valLooMin$--\valLooMax. Removing the \valStructN\ galaxies in overdensity candidates of \citetalias{zhu_romanxyz_2026} or in the three $\Delta z=0.01$ bins with the largest excess changes $A$ by $\valStructDA\pm\valStructDAErr$. Placing the galaxies at random positions within their depth areas while keeping their redshifts gives $A=\valNullMean\pm\valNullSd$ over \valNullN\ realizations, none of which reaches the measured amplitude. This null amplitude is not zero because the shuffled galaxies keep their redshifts and therefore still trace structures along the line of sight. For galaxies that follow linear theory ($A=1$), this effect alone gives $A\approx\xcNullExpRob$, consistent with the null realizations.

We also compare the opacity of individual forest segments with the number of nearby galaxies. The mean \Lya\ opacity increases with the relative galaxy density (Figure~\ref{fig:profile}b), with a slope of $d\Delta\tau_{\rm eff}/d(\Sigma/\langle\Sigma\rangle)=\dmSlopeRob\pm\dmSlopeErrRob$. Linear theory evaluated with the expected galaxy counts, survey geometry, and spectral noise predicts \dmSlopePredRob. Segments of 10, 20, and 50~cMpc give slopes of $\rvSegTenWSlope\pm\rvSegTenWErr$, $\rvSegTwentyWSlope\pm\rvSegTwentyWErr$, and $\rvSegFiftyWSlope\pm\rvSegFiftyWErr$, compared with predictions of \rvSegTenWPred, \rvSegTwentyWPred, and \rvSegFiftyWPred. Keeping the \dmNNonPosRob\ segments with $\langle F\rangle_w\leq0$ and fitting the fractional reduction in mean transmission, $-(\langle F\rangle_w/\langle\bar F\rangle_w-1)$, gives a slope of $\dmSlopeFluxRob\pm\dmSlopeFluxErrRob$.

Individual segments, however, span a wide range of opacities, mostly because of spectral noise and the small number of galaxies per segment. Mock spectra with the noise of the observed segments reproduce this spread. The highest-opacity segments occur mainly in the noisier spectra, so we divide the segments into two halves by noise level and rank their opacities within each half. Of the most opaque tenth, \txStrongOverFrac\% contain at least twice the expected number of galaxies, compared with \txOverBase\% of all segments, \rvHalfOverTwoOfStrongLin\% in mocks with the linear-theory density dependence, and \rvHalfOverTwoOfStrongNull\% in mocks without it. Conversely, \rvOverTwoBelowMed\% of the segments with at least twice the expected galaxy count are less opaque than the median segment. In these data, a single opaque segment is a weak guide to a crowded region.

When we group galaxies by their local density, we find stronger mean absorption around galaxies in denser environments (Figure~\ref{fig:massenv}a). The amplitude rises from $A=\meEnvAOne$ in the quarter of galaxies with the fewest neighbors relative to expectation to \meEnvAFour\ in the quarter with the most. We predict this trend by summing the absorption expected from each galaxy and its neighbors along each sightline. We normalize the prediction to the full sample and compare how the absorption changes with galaxy density. The prediction follows the measurements in all four quartiles. The uncertainty in the densest quartile still allows appreciable heating or ionization there. The \gpEnvR~cMpc counting sphere overlaps the gas we probe. Counting neighbors only at 16--32~cMpc, the crowded and sparse halves differ in amplitude by $\meDADenseOuter\pm\meDADenseOuterErrAdopt$, compared with \meDLDenseOuter\ predicted from the galaxy counts. Adjacent volumes are correlated and we chose this window after inspecting the data, so we do not interpret the difference as a physical scale.

We also find indications of stronger \HI\ absorption around galaxies with higher estimated stellar masses (Figure~\ref{fig:massenv}c). Fitting the linear model to each half gives $A=\cpForestAHigh\pm\cpForestAErrHigh$ for the higher-mass half and $A=\cpForestALow\pm\cpForestAErrLow$ for the lower-mass half, a difference of $\Delta A=\cpForestDA\pm\cpForestDAErr$. To distinguish the dependence on mass from that on \OIII\ luminosity, we compare the \meNMassAtL\ \OIII\ emitters with mass estimates at fixed luminosity or mass. Splitting by mass within \OIII\ luminosity bins gives $\Delta A=\meDAMassAtL\pm\meDAMassAtLErrAdopt$, and splitting by \OIII\ luminosity within mass bins gives $\Delta A=\meDALAtMass\pm\meDALAtMassErrAdopt$. The tentative mass dependence remains at fixed \OIII\ luminosity, with no significant luminosity dependence at fixed mass. The difference keeps its sign under stricter photometric selections, when we omit one redshift octile at a time, and when we rank by mass within environment quartiles.

We test whether the clustering of the two mass groups can account for their difference in absorption. Their galaxy biases differ by $\cpDB\pm\cpDBErr$. Applying the same density--absorption relation to the measured clustering of each half predicts $\Delta A=\cpPredDA\pm\cpPredDAErr$ (Figure~\ref{fig:massenv}b). This prediction is smaller than the measured absorption difference, but the uncertainties still allow clustering alone to explain it. Both the environment and mass predictions assume one relation between matter density and \Lya\ transmission, averaged over the temperature and ionization of the gas. Agreement with them would still allow heating or ionization by the galaxies.

\begin{figure*}[!t]
    \centering
    \includegraphics[width=\textwidth]{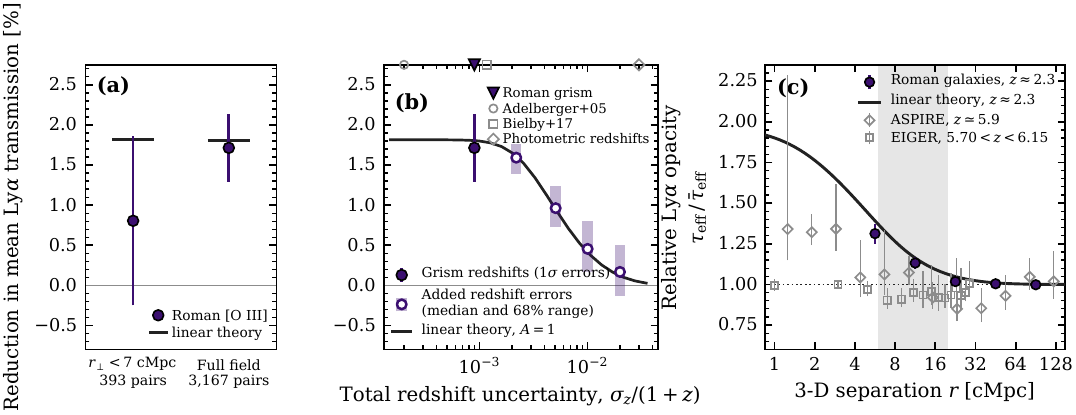}
    \caption{
    Why Roman measurements matter. \textbf{(a)}: The reduction in mean \Lya\ transmission changes with the field of view. \textbf{(b)}: The reduction changes with redshift precision. \textbf{(c)}: Roman adds a cosmic-noon baseline for the relation measured near the end of reionization. Panel (a) shows the reduction in mean \Lya\ transmission in the 6--20~cMpc shell around the \covNGal\ Roman \OIII\ emitters, from galaxy--sightline pairs within \covRperpNarrow~cMpc in projection and from all pairs in the field, with the linear prediction as black ticks. Panel (b) shows the same quantity with the grism redshifts (filled point) and with added redshift scatter (open circles). The top axis marks the precision of the Roman grism, of LBG surveys \citep{adelberger_connection_2005,bielby_vlt_2017}, and of photometric redshifts. Panel (c) shows the effective optical depth relative to the mean at each epoch versus 3D separation, around the Roman emitters (purple) and \OIII\ emitters at $z\approx6$ from ASPIRE \citep[diamonds]{kakiichi_jwst_2025} and EIGER (squares; \citealp{kashino_eiger_2026}). Values above unity mean enhanced absorption. The curves show linear theory, and the gray band marks the 6--20~cMpc shell.
    }
    \label{fig:scales}
\end{figure*}

We also find weaker \Lya\ absorption around galaxies with larger \OIII\ EWs (Figure~\ref{fig:massenv}d), with $\Delta A=\meDAEW\pm\meDAEWErrAdopt$ between the higher- and lower-EW halves. The EW and the estimated stellar mass are anticorrelated ($r=\meEWMassCorr$), so these two trends are related. The difference appears to extend to separations below 4~cMpc, although few galaxy--sightline pairs contribute on these scales. Ionizing radiation from galaxies with strong nebular emission could reduce the neutral hydrogen fraction in their surroundings. Larger Roman samples can test this possibility and, together with models of the gas density and ionizing photon production, help constrain the escape of ionizing photons from galaxies, as in studies near the end of reionization \citep{kakiichi_role_2018}.

\subsection{Density and radiation around quasars} \label{sec:qso}

\begin{figure}[!t]
    \centering
    \includegraphics[width=\columnwidth]{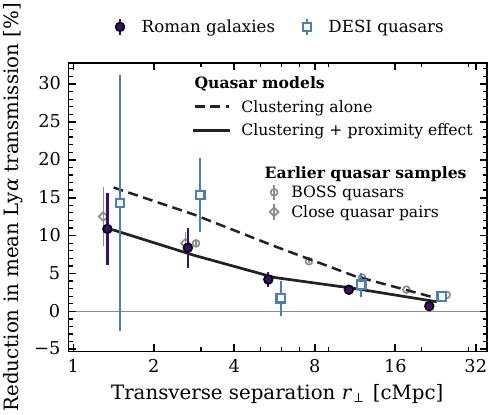}
    \caption{
    The \Lya\ absorption around DESI quasars is slightly higher than around Roman galaxies, yet still consistent with it, although quasar clustering predicts stronger absorption. Reduction in \Lya\ transmission within $|r_\parallel|<\agnPrjRpar$~cMpc versus transverse separation around Roman galaxies (filled circles) and DESI quasars (open squares). The dashed curve is the clustering prediction for quasars, and the solid curve adds the proximity effect of the toy model (Section~\ref{sec:qso}). Gray points show measurements around brighter quasars, converted to our aperture, from BOSS \citep[circles]{font-ribera_large-scale_2013} and close quasar pairs \citep[diamonds]{prochaska_quasars_2013}.
    }
    \label{fig:qso}
\end{figure}

Because quasars cluster more strongly than these galaxies, the \Lya\ absorption around them is potentially stronger. The current data, however, show no significant excess around quasars, and the mean transmission around them is broadly consistent with that around Roman galaxies. Ionizing radiation from quasars can reduce the neutral hydrogen fraction in their dense environments \citep{calverley_measurements_2011}. Along a quasar's own sightline, this radiation produces the line-of-sight proximity effect \citep{bajtlik_quasar_1988,lu_redshift_1991}. Across the line of sight, measuring the transverse proximity effect requires close pairs of foreground and background quasars, and close quasar pairs at $z\approx2$ show excess \HI\ absorption \citep{prochaska_quasars_2013}.
We probe the gas beside each foreground DESI quasar in the spectra of other, more distant quasars, with the same estimator as for the galaxies (Figure~\ref{fig:qso}). Of the \agnNQso\ DESI quasars at $z=\agnQsoZlo$--\agnQsoZhi\ within the footprint and its buffer, \agnPrjNQso\ contribute \agnPrjNPair\ foreground--background pairs within a transverse radius of \agnPrjRperp~cMpc and a line-of-sight half-depth of \agnPrjRpar~cMpc. For \agnPrjNPairOut\ of these pairs, the foreground quasar lies outside the grism footprint.

Within this aperture, the mean \Lya\ transmission is $\agnPrjQsoDef\pm\agnPrjQsoDefErr$\% below the cosmic mean around DESI quasars and $\agnPrjGalDef\pm\agnPrjGalDefErr$\% below it around Roman galaxies, a paired difference of $\agnPrjDiff\pm\agnPrjDiffErr$ percentage points. The quasar clustering measured by BOSS ($b_q=\agnBq$; \citealp{font-ribera_large-scale_2013}) predicts a \agnPrjQsoModDef\% reduction. To see how radiation can change this, we use a toy model in which each quasar emits steadily and isotropically. We extrapolate its $r$-band flux density to 912~\AA\ with $f_\nu\propto\nu^{\txAlphaUV}$ \citep{vanden_berk_composite_2001} and use $f_\nu\propto\nu^{\txAlphaEUV}$ above the ionization threshold \citep{telfer_rest-frame_2002}. With $\Gamma_{\rm UVB}=\txGammaUVB\times10^{-12}$~s$^{-1}$ \citep{becker_new_2013}, the effective optical depth near each quasar becomes $\bar\tau_{\rm eff}/(1+\Gamma_Q/\Gamma_{\rm UVB})$. We add the resulting change in transmission to the clustering prediction and project both through the continuum fit. The predicted reduction then falls to \agnPrjQsoProxDef\%. Both predictions assume that the quasar redshifts scatter by $\sigma_v=\zaccSigmaKms$~\kms, as the grism redshifts do. We have no calibration of this scatter for these quasars. Two effects could weaken the measured absorption relative to the clustering prediction. Quasar radiation could reduce the neutral hydrogen fraction nearby, and quasar redshift errors larger than assumed could spread the absorption along the sightline. The present data cannot distinguish these effects and do not detect a transverse proximity effect.

Among fainter AGN, the Roman line search finds \agnN\ broad-line sources at $z>1.96$ with grade A or B redshifts \citepalias{zhu_romanxyz_2026}. Of these, \agnNCandDesi\ are DESI quasars, and \agnNCandNoDesi\ have no DESI identification and are broad in \OIII, which can also reflect outflows. Only \agnNCandNoDesiSixteen\ of the latter have forest pixels within 16~cMpc (\agnNPairNoDesiSixteen\ pairs), too few to measure a proximity effect around faint AGN. With nebular-line redshifts and galaxy counts around each quasar, larger Roman samples can compare the forest around quasars of different luminosity at fixed clustering and environment.

\subsection{What Roman adds} \label{sec:transverse}

\begin{figure*}[t]
    \centering
    \includegraphics[width=\textwidth]{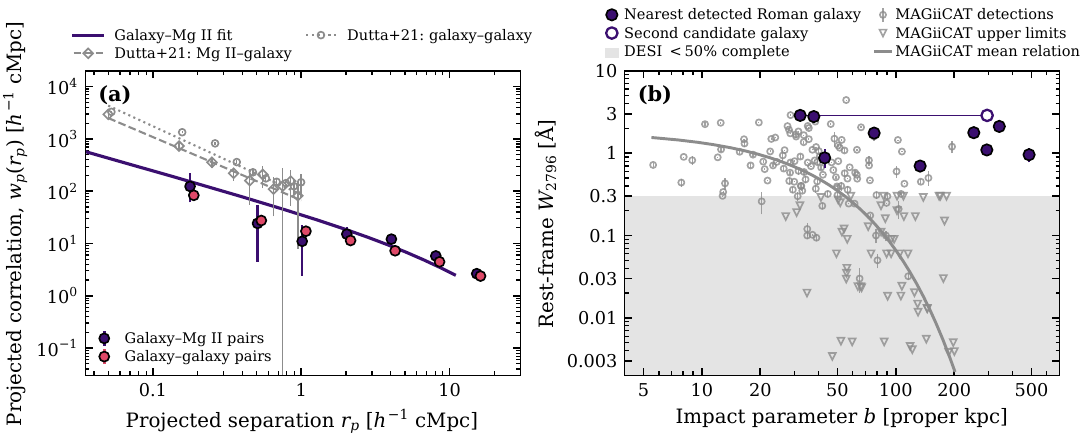}
    \caption{
    Roman galaxies cluster around DESI \MgII\ absorbers, and the closest lie within tens of proper kpc of the sightlines. \textbf{(a)}: Projected correlation function $w_p$ for galaxy--absorber (purple) and galaxy--galaxy (pink) pairs, with a power-law fit to the galaxy--absorber pairs (solid curve). Gray symbols and curves show the \MgII--galaxy and galaxy--galaxy measurements of \citet{dutta_metal-enriched_2021}, scaled to our velocity window. \textbf{(b)}: Rest-frame \MgII\ equivalent width versus impact parameter to the closest detected Roman galaxy (filled) for the \mgWbNabs\ absorbers with a galaxy within $r_p<1$~cMpc. An open, linked symbol marks a second candidate galaxy. Gray symbols and the curve show MAGiiCAT \citep{nielsen_magiicat_2013,nielsen_magiicat_2013-1}. Shading marks where the DESI catalog is less than about 50\% complete.
    }
    \label{fig:mgii}
\end{figure*}

Two features of the Roman data shape this measurement: its wide field and its precise redshifts. Each quasar spectrum samples the gas along a single sightline. Roman's wide field allows us to measure the absorption around galaxies over a larger range of transverse separations from that sightline (Figure~\ref{fig:scales}a). In the 6--20~cMpc shell around \covNGal\ \OIII\ emitters, the mean transmission is $\txCovDef\pm\txCovDefErr$\% below the cosmic mean from \covNPairAll\ galaxy--sightline pairs. Keeping only the \covNPairNarrow\ galaxy--sightline pairs separated by less than \covRperpNarrow~cMpc in projection gives $\covDFNarrowPct\pm\covDFNarrowPctErr$\%. The predicted mean transmission changes little. The wider field gives a much more precise measurement on the scales where galaxies near the end of reionization show enhanced transmission.

Accurate redshifts preserve the line-of-sight separations between galaxies and absorbing gas. Adding scatter of $\sigma_z/(1+z)=0.01$ to the grism redshifts reduces the measured absorption in the 6--20~cMpc shell to \covScatTenFrac\% of its original value. At a photometric precision of \covZPhot, linear theory predicts that only \covModPhotFrac\% of the signal would remain (Figure~\ref{fig:scales}b). In the amplitude fit, added scatter of $\sigma_z/(1+z)=0.01$ and 0.02 raises the uncertainty in the fitted amplitude, $\sigma_A$, from \valZdegErrNat\ to \valZdegErrOneCent\ and \valZdegErrTwoCent, and the photometric redshifts of these galaxies \citepalias{zhu_romanxyz_2026} would give $\sigma_A>\valPzErr$. Together, Roman's wide field and grism redshifts provide the transverse coverage and radial precision needed for this measurement.

We also compare the transmission around galaxies at cosmic noon and near the end of reionization, relative to the cosmic mean at each epoch. Near reionization, the weaker UV background allows ionizing radiation from clustered galaxies to make the surrounding gas more transparent. Around \OIII\ emitters at $z\approx5.9$, ASPIRE finds a more opaque forest within a few cMpc and a more transmissive one at about 20--40~cMpc \citep{kakiichi_jwst_2025}, and EIGER finds enhanced \Lya\ transmission at 6--20~cMpc at $5.70<z<6.15$ \citep{kashino_eiger_2026}. At cosmic noon, we find the opposite behavior over 6--20~cMpc, where the mean \Lya\ transmission around \OIII\ emitters falls below the cosmic mean (Figure~\ref{fig:scales}c). We compare only the sign, because the luminosity limits, averaging windows, and continuum treatments of the samples differ. At $z\approx5.7$, galaxy underdensities occur along both highly opaque sightlines \citep{becker_evidence_2018} and some of the most transmissive ones \citep{christenson_relationship_2023,zhu_galaxy_2026}. At cosmic noon, the mean opacity rises with galaxy density (Section~\ref{sec:massenv}). Measured where the UVB is nearly uniform, this density dependence can help separate the contribution of gas density from that of a fluctuating UVB near the end of reionization.

\subsection{Galaxies near \MgII\ absorbers} \label{sec:mgii}

Next, we turn to metal-enriched gas at lower redshift, where the grism detects galaxies through \Ha\ and \OIII\ and DESI detects \MgII\ absorbers along the same sightlines. We find more galaxies near \MgII\ absorbers than in \nShuffle\ catalogs with the galaxy redshifts shuffled within each depth area. Within $r_p<1$~cMpc and $|\Delta v|<\mgDvWindow$~\kms, we find \nMgGalRobOne\ galaxies near \nMgAbsRobOne\ absorbers, compared with \nMgGalRobOneExp\ expected (Poisson probability \mgPvalRobOne). The velocity window is about four times the grism redshift error. These close associations span $z=\mgZloRob$--\mgZhiRob, a range set by the observed pairs within the \MgII\ catalog window and the grism coverage of \Ha\ and \OIII. At higher redshift, EIGER also finds \MgII\ absorbers around emission-line galaxies at $2.3<z<6.3$ along one sightline, mostly beyond the virial radius \citep{bordoloi_eiger_2024}.

\begin{figure*}[!t]
    \centering
    \includegraphics[width=0.9\textwidth]{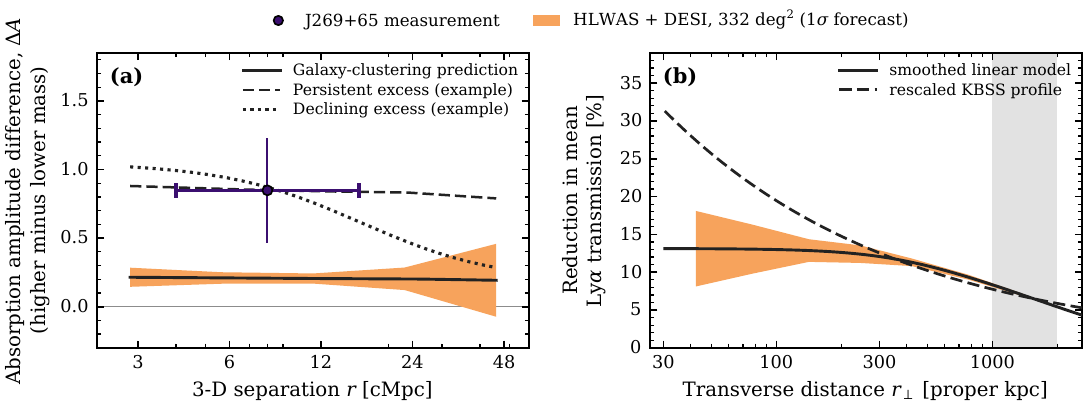}
    \caption{
    The HLWAS can test the scale dependence of the mass difference and measure how steeply \Lya\ absorption rises toward galaxies. Orange shows the forecast $1\sigma$ statistical precision for \hlwasAreaLo~deg$^{2}$ of overlap with DESI, and purple shows the measurement in this field. \textbf{(a)}: Difference in amplitude between the higher- and lower-mass halves versus 3D separation. The solid curve shows the amplitude difference predicted from galaxy clustering. The dashed and dotted curves match the observed amplitude difference at 4--16~cMpc and show two possible behaviors of the excess above the clustering prediction at larger separations: one that persists and one that declines with distance. The purple point gives the measured amplitude difference at 4--16~cMpc. Its horizontal bar marks this separation range, and its vertical bar gives the $1\sigma$ uncertainty. The orange band shows the forecast uncertainty of the forest measurement, centered on the clustering prediction. \textbf{(b)}: Reduction in \Lya\ transmission within $|\Delta v|<\fpInV$~\kms\ versus transverse distance for the smoothed linear model (solid) and the KBSS profile \citep[dashed]{chen_keck_2020-1}, smeared by the Roman redshift errors and rescaled to the same mean absorption at 1--2 proper Mpc (shaded).
    }
    \label{fig:forecast}
\end{figure*}

To measure the clustering, we compare the pair counts at all separations with those expected from the smoothed redshift distribution of each depth area, and fit a power law with a fixed slope $\gamma=1.8$ at $r_p<16$~cMpc (Figure~\ref{fig:mgii}a). The galaxy--absorber correlation length is $r_0=\mgRzeroAg\pm\mgRzeroAgErr\,h^{-1}$~cMpc. The uncertainty is statistical and assumes the fixed slope, and most of the constraint comes from separations above 1~cMpc. \citet{dutta_metal-enriched_2021} measured the correlation at $r_p<1\,h^{-1}$~cMpc around galaxies at $z\approx0.1$--1.5 (median $z\approx1$). Their echelle spectra reach equivalent widths about ten times lower than DESI, and they found $r_0=\litDuttaRzero^{+\litDuttaRzeroHi}_{-\litDuttaRzeroLo}\,h^{-1}$~cMpc with a steeper slope, $\gamma=\litDuttaGamma$. On those small scales, our few pairs lie below their measurements.

On halo scales, the closest detected galaxy lies only 32--43 proper kpc from the sightline for three absorbers (Figure~\ref{fig:mgii}b). Fainter galaxies could lie closer still, so these galaxies need not be the hosts. For the \mgWbNinMag\ systems within the impact-parameter range covered by the MAGiiCAT relation at $z<1.1$, the equivalent widths are all above the mean relation at their respective impact parameters \citep{nielsen_magiicat_2013-1}. MAGiiCAT combines surveys with different selection criteria and includes upper limits \citep{nielsen_magiicat_2013}. Our sample starts from DESI detections, which favors larger equivalent widths at a given impact parameter.

Earlier surveys found a high incidence of \MgII\ absorption at small impact parameters around luminous galaxies \citep{steidel_field_1994,steidel_quasar_1997}. Within the grism footprint, \nMgAbsHaloRob\ of the \nMgAbsFootRob\ absorbers, all at redshifts where \Ha\ or \OIII\ falls in the grism band, have a catalogued Roman galaxy within \mgHaloPkpc~proper kpc at the absorber redshift. Our sample requires detectable \Ha\ or \OIII\ emission, and overlapping quasar spectra can make galaxies close to the sightlines harder to identify. A targeted search for foreground nebular emission in the quasar grism spectra at the known absorber redshifts could identify additional counterparts, following the near-infrared \Ha\ searches for DLA galaxies by \citet{bunker_limits_1999}.

\section{What the Full Roman Survey Can Test} \label{sec:forecast}

The HLWAS can test how far the mass dependence of \Lya\ absorption extends, whether gas in the densest regions absorbs less than the galaxy counts predict, and how steeply absorption rises toward galaxies (Figure~\ref{fig:forecast}). We forecast its precision from the uncertainties measured in \fieldJName. For the mass and environment tests, we scale this field's uncertainties by the gain in precision forecast for projected galaxy--forest measurements at comparable separations. For halo gas, we scale the errors as the inverse square root of the number of close pairs. We consider two areas of overlap with DESI, \hlwasAreaLo\ and \hlwasAreaHi~deg$^{2}$, the Medium-tier areas in the Northern Galactic Cap and north of declination $-20^{\circ}$ in the 2025 survey design \citep{observations_time_allocation_committee_roman_2025}. Above the Medium-tier flux limit, the \OIII+\Hb\ emitters at $z>1.96$ should reach \densMedOpt--\densMedCons~deg$^{-2}$, and we assume \desiQsoDens\ DESI quasars~deg$^{-2}$. Figure~\ref{fig:forecast} uses \hlwasAreaLo~deg$^{2}$ and \densMedOpt\ emitters~deg$^{-2}$.

If the absorption difference between the higher- and lower-mass galaxies exceeds the clustering prediction, the HLWAS can measure how far this excess extends. An excess that fades with distance would point to conditions near the galaxies, such as halo gas or feedback. An excess persisting over tens of cMpc would point to the large-scale density. The Medium tier would measure the absorption amplitude difference $\Delta A$ to $\pm\fpMassErrMedLo$--\fpMassErrMedHi\ (Figure~\ref{fig:forecast}a), compared with $\pm\cpForestDAErr$ in this field. The difference between the measured $\Delta A$ and the clustering prediction would be measured to $\pm\fpMassResErrMedLo$--\fpMassResErrMedHi, including the uncertainty in the prediction and its covariance with the forest measurement. The corresponding uncertainty here is $\pm\cpDiffErr$. In mock catalogs, the clustering prediction exceeds the input difference of \fpMassClustMockIn\ by \fpMassClustMockBias. The full survey will therefore need a calibrated clustering prediction.

The HLWAS can also test whether gas in the densest regions absorbs less than the galaxy counts predict. Extra ionization or heating could lower the neutral hydrogen abundance there. A 10\% reduction in absorption would be measurable if these regions can be identified reliably. Including fainter neighbors changes the inferred environments: \gpTierNSwitch\ of the \gpTierNCen\ galaxies above the Medium-tier flux limit move from one side of the median density to the other. The Deep tier can test how well the brighter galaxies available in the Medium tier identify the densest quartile.

Close galaxy--sightline pairs can measure how steeply the absorption rises toward galaxies, which helps us understand the gas physics on small scales. Within 1 proper Mpc and $|\Delta v|<\fpInV$~\kms\ of Roman galaxies, the mean transmission is $\fpInDefMeas\pm\fpInDefMeasErr$\% below the cosmic mean. Both the smoothed linear model and the steeper KBSS profile \citep{rudie_gaseous_2012,chen_keck_2020-1} reproduce this value when rescaled to the same mean absorption at 1--2 proper Mpc. This aperture gives little information about the inner profile because \fpInFracOuterPct\% of the pairs lie at 600--1000 proper kpc. The two profiles diverge at 30--200 proper kpc (Figure~\ref{fig:forecast}b), where we have only \fpInNPairCoreObs\ pairs. The Medium tier could provide \fpInNPairCoreMed. On these scales, the shape of the linear model also depends on the smoothing scale $R_s$ (Section~\ref{sec:model}).

These forecasts assume the DESI quasar density. Southern spectroscopic surveys such as 4MOST \citep{richard_4most_2019} can add overlapping area. Denser background sampling with faint LBG spectra, as planned for future DESI programs, would add sightlines near each galaxy: a hypothetical \fpForestHyp\ forests~deg$^{-2}$ would improve the precision at 4--16~cMpc by a factor of \fpForestGainShell.

\section{Conclusions} \label{sec:summary}

1.~At 4--16~cMpc from Roman \OIII+\Hb\ emitters, the mean \Lya\ transmission is \xcLitOursPct\ below the cosmic mean. The surrounding galaxy counts predict how the absorption increases from low- to high-density environments. We find indications of stronger absorption around galaxies with higher estimated stellar masses and weaker absorption around those with larger \OIII\ EWs. Whether galaxy clustering accounts for the mass dependence remains open.

2.~Quasars cluster more strongly than these galaxies, and the mean \Lya\ absorption around them is slightly higher, yet still consistent with that around the galaxies. Absorption weaker than the clustering prediction could reflect ionizing radiation or quasar redshift errors. The present data cannot distinguish these effects.

3.~At lower redshift ($z=\mgZloRob$--\mgZhiRob), Roman galaxies also cluster around \MgII\ absorbers in the DESI spectra. The closest associations reach projected separations of tens of proper kpc, extending the galaxy--gas comparison to cool, metal-enriched gas on halo scales.

4.~Our first look shows that Roman can probe the galaxy--IGM connection across a range of stellar masses, emission-line strengths, and environments. The HLWAS can test whether the absorption difference between higher- and lower-mass galaxies exceeds the clustering prediction and, if so, how far this excess extends. An excess confined to the vicinity of galaxies would point to gas in and around their halos. An excess persisting over tens of comoving Mpc might point to the large-scale density. The same wide fields that make these tests possible also set the cosmic-noon baseline for galaxy--IGM measurements near the end of reionization.

\begin{figure}[!t]
    \centering
    \includegraphics[width=\columnwidth]{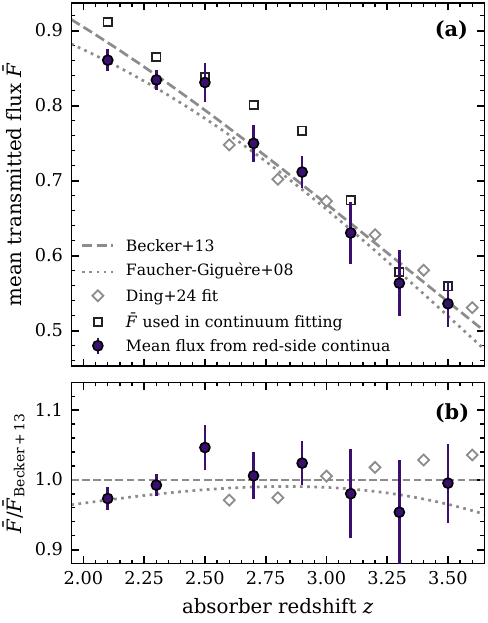}
    \caption{
    Mean \Lya\ transmission of the DESI forests behind \fieldJName. \textbf{(a)}: $\bar F$ estimated from red-side power-law continua (filled points, bootstrap errors over quasars), the normalization used in the continuum fit (open squares), published fits (gray lines), and the \citet{ding_new_2024} fit to the \Lya\ opacity corrected for metal lines and optically thick absorbers (open diamonds, their Figure~10). \textbf{(b)}: The red-side estimates and the \citet{ding_new_2024} fit relative to \citet{becker_refined_2013}.
    }
    \label{fig:meanflux}
\end{figure}

\begin{acknowledgements}
Y.Z., E.E., C.N.A.W., and Z.M.\ acknowledge support from the NIRCam Science Team contract to the University of Arizona, NAS5-02105. Y.Z.\ is also supported by JWST Program \#6434. T.E., F.H.-P., E.K., Y.-H.H., E.M., and J.X.\ are supported by NASA Roman WFS 22-ROMAN22-0016. 
LCK acknowledges the support of a Royal Society University Research Fellowship (grant number URF$\backslash$R1$\backslash$251793). AJB acknowledges funding from the ``FirstGalaxies'' Advanced Grant from the European Research Council (ERC) under the European Union's Horizon 2020 research and innovation program (Grant agreement No.~789056). 
We thank the Roman Project and the teams who planned, executed and processed the commissioning observations, the Roman Galaxy Redshift Survey Project Infrastructure Team for \texttt{roman\_disperser}, and the NEXUS team for the NIRSpec redshifts. This work is based on observations made with the NASA Nancy Grace Roman Space Telescope. Roman is supported by NASA's Science Mission Directorate. The data were obtained from the Mikulski Archive for Space Telescopes at the Space Telescope Science Institute, which is operated by the Association of Universities for Research in Astronomy, Inc., under NASA contract NAS5-26555 for Roman. These observations are associated with the Commissioning Program, PIDs 1012, 1013, and 1033.
This research used data obtained with the Dark Energy Spectroscopic Instrument (DESI). DESI construction and operations is managed by the Lawrence Berkeley National Laboratory. This material is based upon work supported by the U.S. Department of Energy, Office of Science, Office of High-Energy Physics, under Contract No. DE--AC02--05CH11231, and by the National Energy Research Scientific Computing Center, a DOE Office of Science User Facility under the same contract. Additional support for DESI was provided by the U.S. National Science Foundation (NSF), Division of Astronomical Sciences under Contract No. AST-0950945 to the NSF's National Optical-Infrared Astronomy Research Laboratory; the Science and Technology Facilities Council of the United Kingdom; the Gordon and Betty Moore Foundation; the Heising-Simons Foundation; the French Alternative Energies and Atomic Energy Commission (CEA); the National Council of Humanities, Science and Technology of Mexico (CONAHCYT); the Ministry of Science and Innovation of Spain (MICINN), and by the DESI Member Institutions: \url{www.desi.lbl.gov/collaborating-institutions}. The DESI collaboration is honored to be permitted to conduct scientific research on I'oligam Du'ag (Kitt Peak), a mountain with particular significance to the Tohono O'odham Nation. Any opinions, findings, and conclusions or recommendations expressed in this material are those of the author(s) and do not necessarily reflect the views of the U.S. National Science Foundation, the U.S. Department of Energy, or any of the listed funding agencies.

This work has made use of data from the European Space Agency (ESA) mission Euclid (\url{https://www.cosmos.esa.int/euclid}), processed by the Euclid Consortium (\url{https://www.euclid-ec.org/}).

This manuscript benefited from language editing with ChatGPT-6 Pro (OpenAI), and the development of \romanxyz\ and this analysis were assisted by Claude Code with Claude Opus 5.5 (Anthropic). The authors have reviewed and verified the generated content presented in this paper.
We respectfully acknowledge the University of Arizona is on the land and territories of Indigenous peoples. Today, Arizona is home to 22 federally recognized tribes, with Tucson being home to the O'odham and the Yaqui. The university strives to build sustainable relationships with sovereign Native Nations and Indigenous communities through education offerings, partnerships, and community service.
\end{acknowledgements}

\facilities{Roman(WFI), JWST(NIRSpec), Mayall(DESI)}
\software{
{\tt astropy} \citep{astropy_collaboration_astropy_2013,astropy_collaboration_astropy_2018,astropy_collaboration_astropy_2022},
{\tt matplotlib} \citep{hunter_matplotlib_2007},
{\tt romancal} \citep{brett_graham_spacetelescoperomancal_2026},
{\tt numpy} \citep{van_der_walt_numpy_2011},
{\tt scipy} \citep{virtanen_scipy_2020},
{\tt shapely} \citep{gillies_shapely_2026},
\romanxyz\ \citepalias{zhu_romanxyz_2026}
}

\appendix

\section{Mean Transmission of the DESI Forests} \label{app:meanflux}

To evaluate our mean-transmission measurements, we measure $\bar F$ independently of the continuum fit and compare it with published values. The continuum fit in Section~\ref{sec:model} constrains the product $C\bar F$, so it does not determine $\bar F$ independently. The mean-transmission normalization used in that fit differs from the measurements of \citet{becker_refined_2013} by $\mfUsedLo$ to $+\mfUsedHi$\%. To measure $\bar F$ independently, we fit power laws $f_\lambda\propto\lambda^{\alpha}$ to line-free windows at rest-frame \mfWinLo--\mfWinHi~\AA\ and extrapolate them below \mfLamBrk~\AA\ with the extreme-ultraviolet slope of \citet{telfer_rest-frame_2002}. We then average $f/C$ over rest-frame \mfLamLo--\mfLamHi~\AA\ for the \mfNQso\ DESI quasars within $0.5^{\circ}$ of the footprint whose red-side continuum has S/N~$\geq\mfSNMin$ per pixel (Figure~\ref{fig:meanflux}). Across $\mfZlo<z<\mfZhi$, the mean transmitted flux is $\mfRatio\pm\mfRatioErr$ times that of \citet{becker_refined_2013}, with no bin deviating by more than \mfMaxDev\%. The shallower EUV slope of \citet{stevans_hst-cos_2014} lowers every bin by about 2.5\%. Figure~\ref{fig:meanflux} also compares our measurements with the fit of \citet{faucher-giguere_direct_2008} and, above $z=2.5$, with the recent measurement of \citet{ding_new_2024} from the \Lya\ and Ly$\beta$ forests. The forests behind \fieldJName\ have a mean transmission consistent with published measurements at the same redshifts.

\bibliography{references}{}
\bibliographystyle{aasjournalv7}

\end{document}